\documentclass[letterpaper]{article}

\usepackage[T1]{fontenc}
\usepackage{amsmath}
\usepackage{booktabs}
\usepackage{textcomp}
\usepackage{geometry}
\usepackage{setspace}
\usepackage[super,sort&compress]{natbib}

\usepackage{graphicx}
\usepackage{float}
\newfloat{scheme}{htbp}{los}
\floatname{scheme}{Scheme}
\floatname{chart}{Chart}
\newfloat{graph}{htbp}{loh}
\usepackage[version = 4]{mhchem}
\usepackage{siunitx}

\newcommand*{\twopr}{\ensuremath{2P_r}}

\newcommand*{\hzo}{\ce{Hf_{0.5}Zr_{0.5}O2}}
\newcommand*{\hfox}{\ce{HfO2}}
\newcommand*{\zrox}{\ce{ZrO2}}
\newcommand*{\tino}{\ce{TiN}}
\newcommand*{\alox}{\ce{Al2O3}}
\newcommand*{\wox}{\ce{WO_x}}
\newcommand*{\sio}{\ce{SiO2}}

\usepackage{authblk}
\author[1]{Elisa Zaccaria*}
\author[1]{Valeria Bragaglia*}
\author[1]{Marilyne Sousa}
\author[1]{Natalie Wende}
\author[1]{Maxime Saillen}
\author[1]{Donato Francesco Falcone}
\author[1]{Antonio La Porta}
\author[1]{Bert Jan Offrein}
\author[1]{\\Saketh Ram Mamidala}
\affil[1]{IBM Research Europe -- Zurich, R\"{u}schlikon 8803, Switzerland}

\title{Period-Engineered \ce{HfO2/ZrO2} Nanolaminates for BEOL-Compatible \ce{WO_x}-Integrated Ferroelectric Capacitors}
\date{*Email: eza@zurich.ibm.com\\
      *Email: vbr@zurich.ibm.com}
      
\begin{document}
\maketitle

\begin{abstract}
Ferroelectric \hfox/\zrox{} capacitors integrated into a \wox{}-based platform are promising building blocks for BEOL-compatible in-memory computing. Alternating \hfox{} and \zrox{} sublayers in a nanolaminate rather than a solid solution configuration can shift the balance among competing crystallographic phases and modify the ferroelectric response. Here we compare three \hfox/\zrox{} growth configurations with the same total thickness ($\approx$ 10\,nm), electrode stack and millisecond flash-lamp annealing conditions: a solid-solution HZO reference (SS), a fine-period nanolaminate (NL1, 0.5\,nm sublayers), and a coarse-period nanolaminate (NL2, 1.7\,nm sublayers). 
The electrical response was nonmonotonic: NL1 reached $\twopr{}=36.1\,\mu$C\,cm$^{-2}$, approximately 25\% above SS at comparable coercive fields, whereas NL2 fell 15\% below SS. The NL1 advantage also appeared in the capacitive response: its capacitive memory window was 66\% larger than that of SS at a common subcoercive bias. Grazing-incidence X-ray diffraction showed that NL1 had an approximately 10\% narrower main HZO diffraction peak and a less pronounced monoclinic shoulder than SS, providing structural evidence of a modified crystalline microstructure alongside the enhanced electrical response. All configurations retained measurable polarization windows through $10^{8}$ stress cycles.
These results identify the nanolaminate period as an effective process parameter for this \wox-integrated platform, with fine-period nanolaminates improving polarization and capacitive modulation.
\end{abstract}

\section*{Keywords}
BEOL; ferroelectric capacitors; HZO nanolaminates; \wox; nanolaminate period; remanent polarization; millisecond flash-lamp annealing; in-memory computing

\section{Introduction}
\label{sec:intro}

The energy and latency associated with data movement increasingly limit conventional computing systems, particularly in data-intensive applications such as artificial intelligence. In von Neumann architectures, the physical separation of memory and processing units requires repeated data transfers between the two. In-memory computing (IMC) reduces this overhead by performing operations where the data are stored, for example in crossbar arrays of nonvolatile memristive devices.\cite{burr2017neuromorphic,gokmen2016crosspoint,zidan2018,lanza2022}

Ferroelectric devices are attractive for these architectures because their remanent polarization can be programmed by an electric field and provides nonvolatile storage.\cite{oh2017synapse,halter2020,imc_review2024} In ferroelectric capacitors (FeCAPs), voltage pulses switch ferroelectric domains to set the remanent polarization. Because the small-signal capacitance depends on the polarization state, the programmed state can be read by measuring the capacitance at a fixed subcoercive bias. Partial domain switching can produce intermediate capacitance levels that encode analog synaptic weights.\cite{baigol2026imw}

Among the available ferroelectric materials, hafnium zirconium oxide (HZO) is particularly appealing because it is compatible with complementary metal-oxide-semiconductor (CMOS) processing.\cite{boscke2011,muller2012hzo,schroeder2022review,halter2020} Its integration in the back end of line (BEOL), however, requires a restricted thermal budget, commonly associated with processing temperatures of approximately 400\,\textdegree C or below.\cite{halter2020,lehninger2020furnace,begonlours2024}

The ferroelectric response of HZO is generally linked to a metastable polar orthorhombic phase that competes with nonpolar monoclinic and tetragonal phases. The resulting electrical properties are therefore sensitive to the film composition and thickness, interfaces, electrodes, grain structure, and crystallization conditions.\cite{materlik2015origin,park2019nlmechanism,halterPhD2022,lee_domains_2021} Millisecond flash-lamp annealing (ms-FLA) can crystallize HZO within a restricted thermal budget by combining a moderate preheat with a short, high-energy pulse. For 10\,nm HZO films, ms-FLA has produced ferroelectric properties comparable to those obtained after a substantially longer, higher-temperature rapid thermal anneal.\cite{msfla2018apl}

The formation of a nanolaminate by alternating \hfox{} and \zrox{} sublayers offers an additional means of controlling phase formation and the ferroelectric response relative to a homogeneous \hzo{} film.
Engineering \hfox/\zrox{} into superlattices has enabled mixed ferroelectric--antiferroelectric order at total thicknesses of approximately 2\,nm and enhanced ferroelectric stability through period control in epitaxial films, demonstrating the benefits of nanoscale layering.\cite{cheema2022superlattice,superlattice2025natcomm}
In polycrystalline films, the benefits of nanolaminate deposition depend on the individual sublayer thicknesses, material stack, and processing conditions. The relationship between deposition sequence and ferroelectric phase selection remains an active question.\cite{nlengineering2017acsami,park2019nlmechanism,structural2024nanolaminate,ke2024switching,kaatranen2026superlattice,lehninger2023superlattice}

The \wox-integrated HZO platform addresses the BEOL thermal constraint and provides capacitive readout without requiring noble metals or high-temperature processing.\cite{halter2020,begonlours2024}
Within this platform, \hfox/\zrox{} nanolaminates have enabled BEOL-compatible synaptic operation.\cite{begonlours2024}
Previous capacitor work also reported improvements in remanent polarization and capacitance.\cite{begonloursmulti}
Alongside these advances in deposition-sequence engineering, studies of \wox{} interlayers have investigated their influence on polarization and reliability in HZO capacitors, highlighting the role of interface engineering. \cite{kim2025woxinterlayer,afroze2026wox}

The capacitive response is relevant to potential IMC applications and provides a further motivation for studying these structures.
A capacitance difference between programmed polarization states at a common read bias defines a capacitive memory window (CMW), offering the prospect of low-bias, nondestructive readout.\cite{halter2020,begonlours2024,kim2025woxinterlayer,afroze2026wox}
Recent work on BEOL-integrated \hfox/\zrox{} nanolayers has demonstrated programmable capacitance states, supporting the relevance of capacitive modulation in this platform.\cite{baigol2026imw}
Building on these demonstrations, a comparison of nanolaminate periods at matched nominal film thickness, electrode stack, and ms-FLA conditions is needed to determine how the deposition sequence affects polarization, wake-up, endurance, and subcoercive capacitive modulation, and how these electrical changes relate to the film structure.

The objective of this study is twofold: (i)~to determine how the nanolaminate period affects ferroelectric performance and capacitive modulation relative to a solid-solution reference in the \wox-integrated, ms-FLA platform, and (ii)~to relate the observed electrical behavior to differences in the film structure. We compare a solid-solution HZO reference (SS) with a fine-period nanolaminate (NL1, $10\times$[0.5\,nm \zrox{}/0.5\,nm \hfox{}]) and a coarse-period nanolaminate (NL2, $3\times$[1.7\,nm \zrox{}/1.7\,nm \hfox{}]), all with the same nominal total thickness ($\approx$ 10\,nm), electrode stack, and crystallization conditions. After describing the fabrication and characterization methods, we present the electrical characterization of the three configurations, including wake-up, positive-up-negative-down (PUND) measurements, endurance, and subcoercive capacitance measurements. These results are then discussed alongside grazing-incidence X-ray diffraction (GIXRD) and cross-sectional scanning transmission electron microscopy (STEM) analyses to assess the relationship between deposition sequence, film structure, and device performance.

\section{Experimental Section}
\label{sec:experimental}

\subsection{Samples and fabrication}
\begin{figure}[H]
  \centering
  \includegraphics[width=\linewidth]{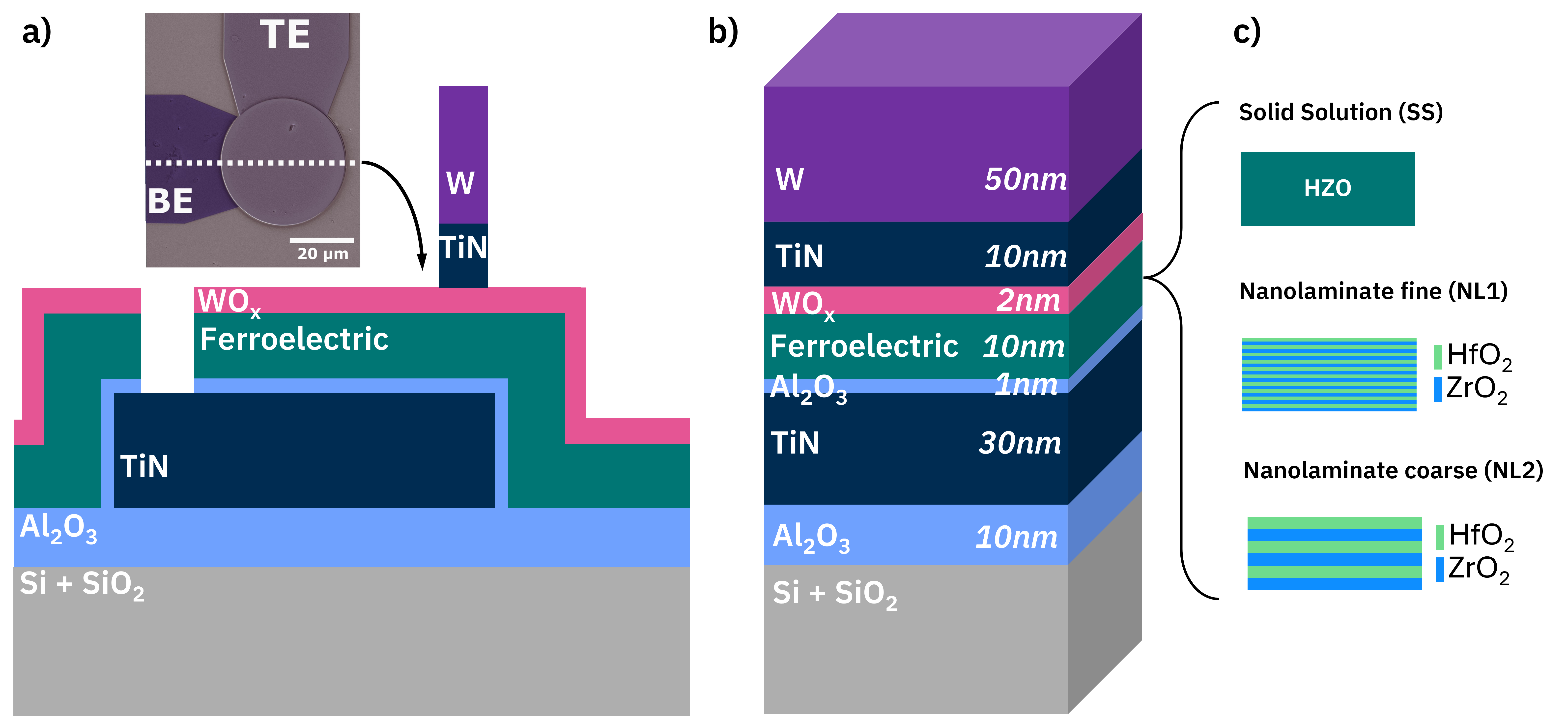}
  \caption{Device structure of the \wox-integrated FeCAP. \textbf{(a)}~Cross-sectional schematic of the device (not to scale). The inset shows an optical micrograph of a fabricated device with a 20\,$\mu$m-radius circular top electrode. The dashed white line in the inset marks the cross-sectional plane.\textbf{(b)}~Layer sequence (not to scale): Si/\sio{} substrate, 10\,nm \alox{} diffusion barrier, 30\,nm \tino{} bottom electrode (BE), 1\,nm \alox{} scavenging barrier, $\sim$10\,nm HZO ferroelectric layer (SS, NL1, or NL2---see Table~\ref{tbl:ald}), 2\,nm \wox{}, 10\,nm \tino{} + 50\,nm W top electrode (TE). (c) Schematics of the SS, NL1, and NL2 deposition configurations (Table ~\ref{tbl:ald}).}
  \label{fgr:process}
\end{figure}

BEOL-compatible \wox-integrated FeCAPs were fabricated in a cross-point configuration using three ferroelectric material configurations, as shown in Figure~\ref{fgr:process}.

The process flow was identical for all samples except for the deposition of the ferroelectric (FE) oxide layer. The samples were fabricated on a Si substrate with a 200\,nm thermally grown \sio{} layer. Prior to bottom-electrode (BE) deposition, a 10\,nm \alox{} layer was deposited at 300\,\textdegree C by plasma-enhanced atomic layer deposition (PE-ALD) to limit oxygen exchange between the \sio{} and the BE. For the BE, a 30\,nm \tino{} layer was deposited (390 cycles) at 300\,\textdegree C using a tetrakis(dimethylamino)titanium (TDMAT) precursor and \ce{N2} plasma. The BE pads were patterned into devices of 20 and 40\,$\mu$m radius.
The active stack was deposited on the patterned bottom electrodes by PE-ALD. A 1\,nm \alox{} layer was deposited between the \tino{} bottom electrode and the FE oxide to limit oxygen scavenging by the electrode. The FE oxide deposition conditions for the three samples (SS, NL1, and NL2) are listed in Table~\ref{tbl:ald}.

\begin{table}[H]
  \caption{PE-ALD deposition conditions for the three ferroelectric HZO configurations (total thickness $\approx$ 10\,nm, deposition temperature 300\,\textdegree C, \ce{O2} plasma in all cases).}
  \label{tbl:ald}
  \centering
  \begin{tabular}{@{}llll@{}}
    \toprule
    Sample & FE oxide & Cycle sequence & Sublayer thickness \\
    \midrule
    SS  & \hzo        & $55\times$(1\,cy \hfox{}\textsuperscript{a} + 2\,cy \zrox{}\textsuperscript{b}) & --- \\
    NL1 & \zrox/\hfox & $10\times$(10\,cy \zrox{}\textsuperscript{b} + 5\,cy \hfox{}\textsuperscript{a}) & $\approx$0.5 / 0.5\,nm \\
    NL2 & \zrox/\hfox & $3\times$(34\,cy \zrox{}\textsuperscript{b} + 17\,cy \hfox{}\textsuperscript{a}) & $\approx$1.7 / 1.7\,nm \\
    \bottomrule
  \end{tabular}
  \\
  \textsuperscript{\emph{a}} ~\hfox{} precursor: TEMAH, tetrakis(ethylmethylamino)hafnium;
  \textsuperscript{\emph{b}} ~\zrox{} precursor: ZrCMMM, bis(methyl-$\eta^5$-cyclopentadienyl)methoxymethylzirconium.
\end{table}

A 20\,nm W layer was sputtered onto the FE oxide as a capping layer for the crystallization step. Crystallization was performed by ms-FLA using a 375\,\textdegree C preheat/background temperature followed by a 20\,ms, \(70\,\mathrm{J}\,\mathrm{cm}^{-2}\) flash pulse. The W capping layer was then removed by wet etching. A 2\,nm \wox{} layer was deposited by PE-ALD (45 cycles at 375\,\textdegree C) using a \ce{(BuN)2W(NMe2)2} precursor and \ce{O2} plasma. The top electrode consisted of a 10\,nm PE-ALD \tino{} layer followed by a 50\,nm sputtered W layer for easier probing; vias to the BE were opened by inductively coupled plasma (ICP) etching.

\subsection{Characterization}
\label{sec:charact}
Electrical measurements were carried out on circular devices of 20 and 40\,$\mu$m radius. Ferroelectric characterization, including wake-up, PUND, and endurance measurements, was performed using a TF~Analyzer~2000 (aixACCT), with the signal applied to the W/\tino{} top electrode and the \tino{} bottom electrode grounded. Wake-up cycling was applied before comparing the electrical properties. Two bipolar cycling protocols were used. Method~1 employed a three-step amplitude ramp of 1000 cycles each at $\pm3.5$\,V, $\pm4.0$\,V, and $\pm4.5$\,V (all at 1\,kHz) to study the gradual wake-up process. Method~2 consisted of a single step of 1000 cycles at $\pm4.5$\,V and 1\,kHz. 

Following wake-up, ferroelectric switching was characterized by PUND measurements at $\pm4.5$\,V and 1\,kHz. Lower measurement amplitudes were also used to evaluate the voltage dependence of the polarization window.
Endurance cycling was performed using a bipolar triangular waveform at $\pm3.0$\,V and 100\,kHz. 
Cycling was interrupted at selected cycle counts for dynamic-hysteresis measurements (DHM) at $\pm3.5$\,V and 1\,kHz. 
Compared with wake-up, the lower amplitude reduced voltage stress during prolonged cycling while maintaining ferroelectric switching, and the higher frequency enabled practical acquisition of large cycle counts. Identical cycling conditions were applied to all configurations to compare their degradation under a common electrical protocol.
Capacitance--voltage measurements were performed using an Agilent~B1500A at 1\,kHz over a double voltage sweep between $\pm3.0$\,V .

All reported electric fields were calculated as $E=V/d_\mathrm{oxide}$ using $d_\mathrm{oxide}=13$\,nm (1\,nm \alox{} + 10\,nm HZO + 2\,nm \wox{}).Because the applied voltage is distributed across all three oxide layers, this calculation gives the nominal field averaged over the full stack.
Grazing-incidence X-ray diffraction (GIXRD) was performed on SS and NL1 using Cu\,K$\alpha$ radiation.  Diffraction patterns were recorded over $2\theta=20$--$50^{\circ}$ and background-subtracted before analysis.  Peak deconvolution of the $27$--$33^{\circ}$ region used pseudo-Voigt profiles for the monoclinic m($\bar{1}11$) reflection and the main orthorhombic/tetragonal peak; full-width-at-half-maximum (FWHM) values were extracted from the fits.
Multiple cross-sectional lamellae were prepared by gallium focused ion beam (FIB) and examined by scanning transmission electron microscopy (STEM) using a spherical-aberration-corrected JEOL~ARM200F operated at 200\,kV. SS and NL1 were examined at two process stages: after crystallization of the ferroelectric stack and after completion of device fabrication. Energy-dispersive X-ray spectroscopy (EDS) was performed using a liquid-nitrogen-free silicon-drift detector and JEOL Analysis Station software.

\section{Results and Discussion}

\label{sec:results}
\begin{figure}[H]
  \centering
  \includegraphics[width=\linewidth]{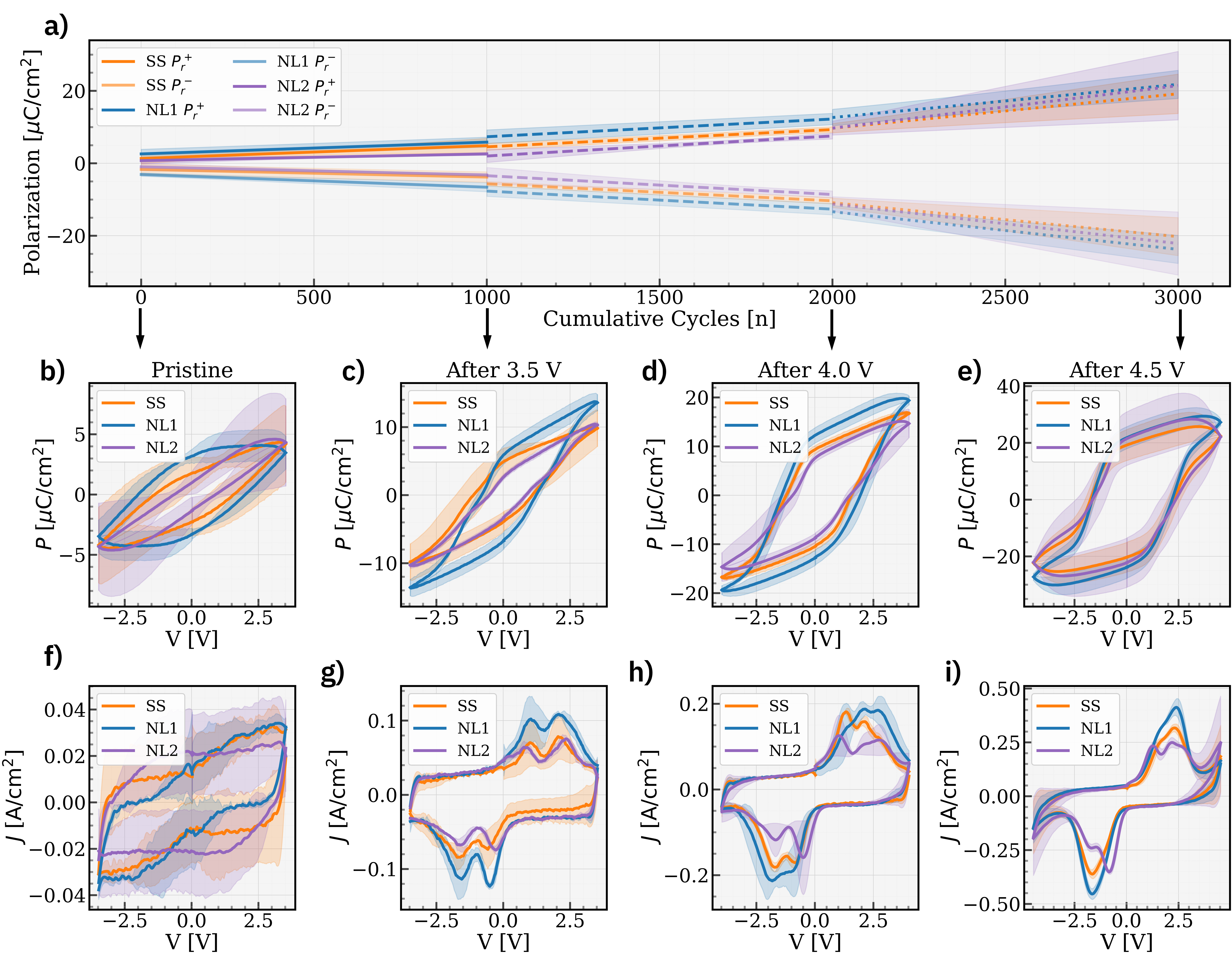}
  \caption{Wake-up behavior measured on four 20~$\mu$m-radius capacitors per chip. Bold traces denote the point-by-point arithmetic mean across devices, and shaded bands indicate $\pm1$ standard deviation. \textbf{(a)}~$P_{\mathrm{r}}^{\pm}$ as a function of cumulative cycle count during the three-step wake-up sequence, comprising $10^{3}$ cycles each at $\pm3.5$, $\pm4.0$, and $\pm4.5$~V at 1~kHz. \textbf{(b--e)}~DHM $P$--$V$ loops and \textbf{(f--i)}~current-density $J$--$V$ characteristics in the pristine state and after each voltage step.}
  \label{fgr:wakeup}
\end{figure}

Ferroelectric characterization began with wake-up cycling. The polarization response of 20\,$\mu$m-radius capacitors was measured during bipolar pulse trains of progressively increasing amplitude (Figure~\ref{fgr:wakeup}a). In the pristine state, all three configurations exhibited pinched, antiferroelectric-like $P$--$V$ loops with little remanent polarization (Figure~\ref{fgr:wakeup}b), as commonly observed in hafnia-based ferroelectrics.\cite{lee_domains_2021}

Each sample was then subjected to the three-step wake-up sequence (Method 1). The $P$--$V$ loops began to open after the first step and opened further as the cycling voltage increased. At the same time, the current peaks became sharper and less separated, consistent with the progressive activation of switchable polarization.\cite{sunil_controlling_2025} The largest change occurred during the $\pm4.5$\,V step. Method~2 therefore used only this last step. Method~1 and Method~2 produced comparable final \twopr{} values within the observed device variability (Supporting Information, Figure S1). No substantial effect of the intermediate voltage steps on the final response was resolved under these conditions.

After wake-up, all three configurations exhibited open hysteresis loops and distinct switching-current peaks (Figure~\ref{fgr:wakeup}b--i). NL1 exhibited the sharpest and largest switching-current peaks. The polarization loops also suggested the ranking subsequently quantified by PUND measurements, with the largest switchable polarization in NL1, followed by SS and NL2. 

Wake-up in hafnia-based ferroelectrics has been linked to several concurrent mechanisms, including oxygen-vacancy redistribution, domain depinning, changes in the polar and nonpolar phase fractions, and ferroelastic reorientation.\cite{lee_domains_2021} The progressive loop opening and convergence of the switching-current peaks observed here are consistent with a reduction in switching constraints and an increase in the polarization participating in switching. These changes could arise from domain depinning and redistribution of internal fields, with phase conversion or ferroelastic reorientation also contributing. Although the present measurements do not isolate these contributions, the contrasting responses under the same wake-up protocol indicate that the deposition sequence influences the evolution of ferroelectric switching. In particular, the sharper switching-current peaks and larger polarization response of NL1 suggest more uniform switching and a greater switchable-polarization contribution than in SS and NL2.

\begin{figure}[H]
  \centering
  \includegraphics[width=\linewidth]{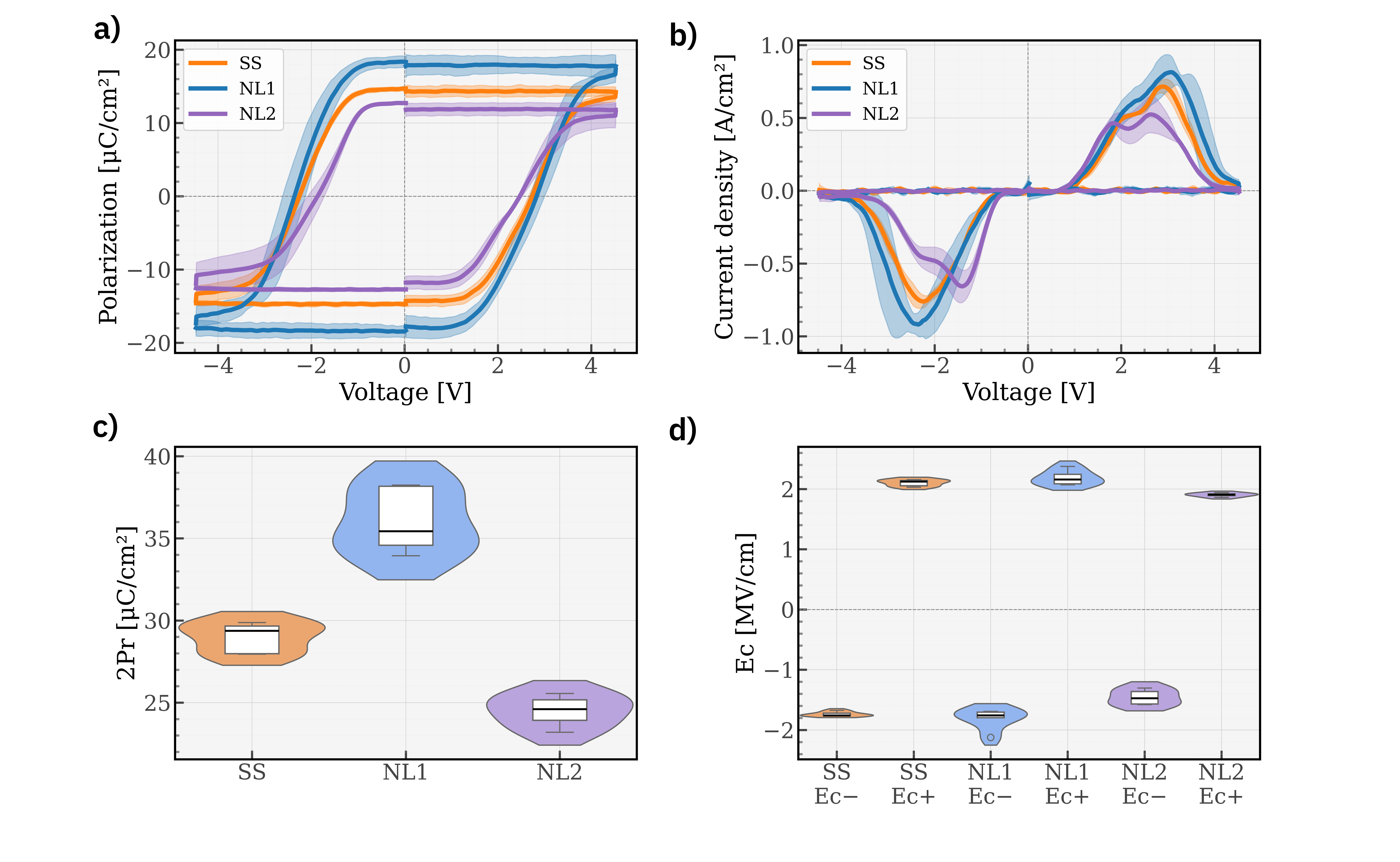}
  \includegraphics[width=\linewidth]{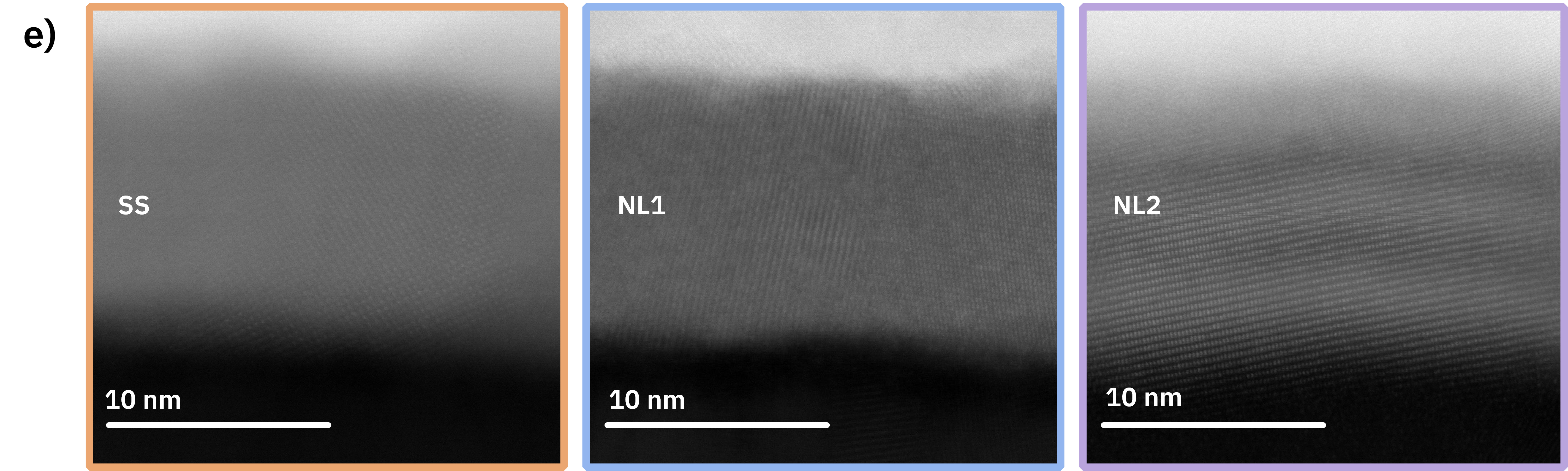}
  \caption{Polarization statistics and representative microstructure. \textbf{(a)}~PUND $P$--$V$ loops and \textbf{(b)}~switching-current-density $J$--$V$ characteristics after wake-up; bold traces denote the point-by-point arithmetic mean across devices, and shaded bands indicate $\pm1$ standard deviation. \textbf{(c)}~\twopr{} and \textbf{(d)}~coercive-field ($E_\mathrm{C}^{\pm}$) distributions for SS, NL1, and NL2. The electrical data in panels (a--d) are based on five capacitors per configuration. \textbf{(e)}~Representative high-resolution HAADF-STEM images of the ferroelectric layer in each stack.}
  \label{fgr:pund}
\end{figure}

Having established the woken-up state, we now turn to quantitative polarization PUND measurements that separate the ferroelectric contribution from parasitic capacitive and leakage currents.
Figure~\ref{fgr:pund}a--d shows the resulting $P$--$V$ and $J$--$V$ characteristics and statistics.

The SS reference showed \(2P_\mathrm{r}=29.0\,\mu\mathrm{C}\,\mathrm{cm}^{-2}\), with coercive fields of \(E_\mathrm{C}^{+}=2.10\,\mathrm{MV}\,\mathrm{cm}^{-1}\) and \(E_\mathrm{C}^{-}=-1.74\,\mathrm{MV}\,\mathrm{cm}^{-1}\). The fine-period NL1 reached \(2P_\mathrm{r}=36.1\,\mu\mathrm{C}\,\mathrm{cm}^{-2}\), approximately 25\% above SS, with \(E_\mathrm{C}^{+}=2.19\,\mathrm{MV}\,\mathrm{cm}^{-1}\) and \(E_\mathrm{C}^{-}=-1.81\,\mathrm{MV}\,\mathrm{cm}^{-1}\), within 5\% of SS. NL1 therefore delivered substantially higher switchable polarization at comparable switching fields.
By contrast, the coarse-period NL2 yielded \(2P_\mathrm{r}=24.5\,\mu\mathrm{C}\,\mathrm{cm}^{-2}\), 15\% below SS, with \(E_\mathrm{C}^{+}=1.90\,\mathrm{MV}\,\mathrm{cm}^{-1}\) and \(E_\mathrm{C}^{-}=-1.46\,\mathrm{MV}\,\mathrm{cm}^{-1}\). 
Its mean coercive-field magnitude was thus approximately 13\% lower than that of SS. The lower polarization at the coarse period is consistent with reports that the ferroelectric response of \hfox/\zrox{} laminates depends strongly on the individual-layer thickness and interfacial structure.\cite{park2019nlmechanism,nlengineering2017acsami,ke2024switching}

For all three configurations, the magnitude of \(E_\mathrm{C}^{+}\) exceeded that of \(E_\mathrm{C}^{-}\), resulting in a shift of the hysteresis loops toward positive applied field. Using the signed coercive fields, the loop-center offset is defined as:
\begin{equation}
  E_\mathrm{shift}
  = \frac{E_\mathrm{C}^{+}+E_\mathrm{C}^{-}}{2}.
  \label{eq:loop-center-offset}
\end{equation}
The resulting mean offsets were \(0.18\), \(0.19\), and \(0.22\,\mathrm{MV}\,\mathrm{cm}^{-1}\) for SS, NL1, and NL2, respectively. These similar values suggest a positive offset common to the device stack. Such an offset can arise from a built-in bias associated with the asymmetric \alox{}/HZO/\wox{} interfaces and from possible asymmetries in charge trapping, defect distribution, or polarization screening. The slightly larger mean offset of NL2 may indicate an additional internal-bias contribution.

The NL1 advantage was not confined to the maximum applied field. 
The voltage dependence of \twopr{} (Supporting Information, Figure~S2) shows that NL1 remained above both SS and NL2 throughout the measured range. At approximately 2\,V (\(1.5\,\mathrm{MV}\,\mathrm{cm}^{-1}\)), \twopr{} was \(18\,\mu\mathrm{C}\,\mathrm{cm}^{-2}\) for NL1, \(13\,\mu\mathrm{C}\,\mathrm{cm}^{-2}\) for NL2, and \(11\,\mu\mathrm{C}\,\mathrm{cm}^{-2}\) for SS. NL1 therefore exceeded SS by a factor of approximately 1.6 at this bias. Above approximately 2.3\,V, SS rose above NL2. At higher voltages, \twopr{} increased more gradually and the NL1-to-SS ratio narrowed to approximately 1.2 at 4.6\,V. NL1 thus retained the largest switchable-polarization window across the measured voltage range, with its relative advantage being most pronounced at low bias. This low-voltage advantage is particularly relevant for BEOL integration, where operating voltages are constrained.

The comparison shows that the effect of the deposition sequence is nonmonotonic: NL1 was the only nanolaminate that remained above SS across the full voltage range, whereas NL2 fell below the reference near saturation.

Having established the NL1 polarization advantage, we next assess whether it persists under prolonged electrical stress.

\begin{figure}[H]
  \centering
  \includegraphics[width=0.8\linewidth]{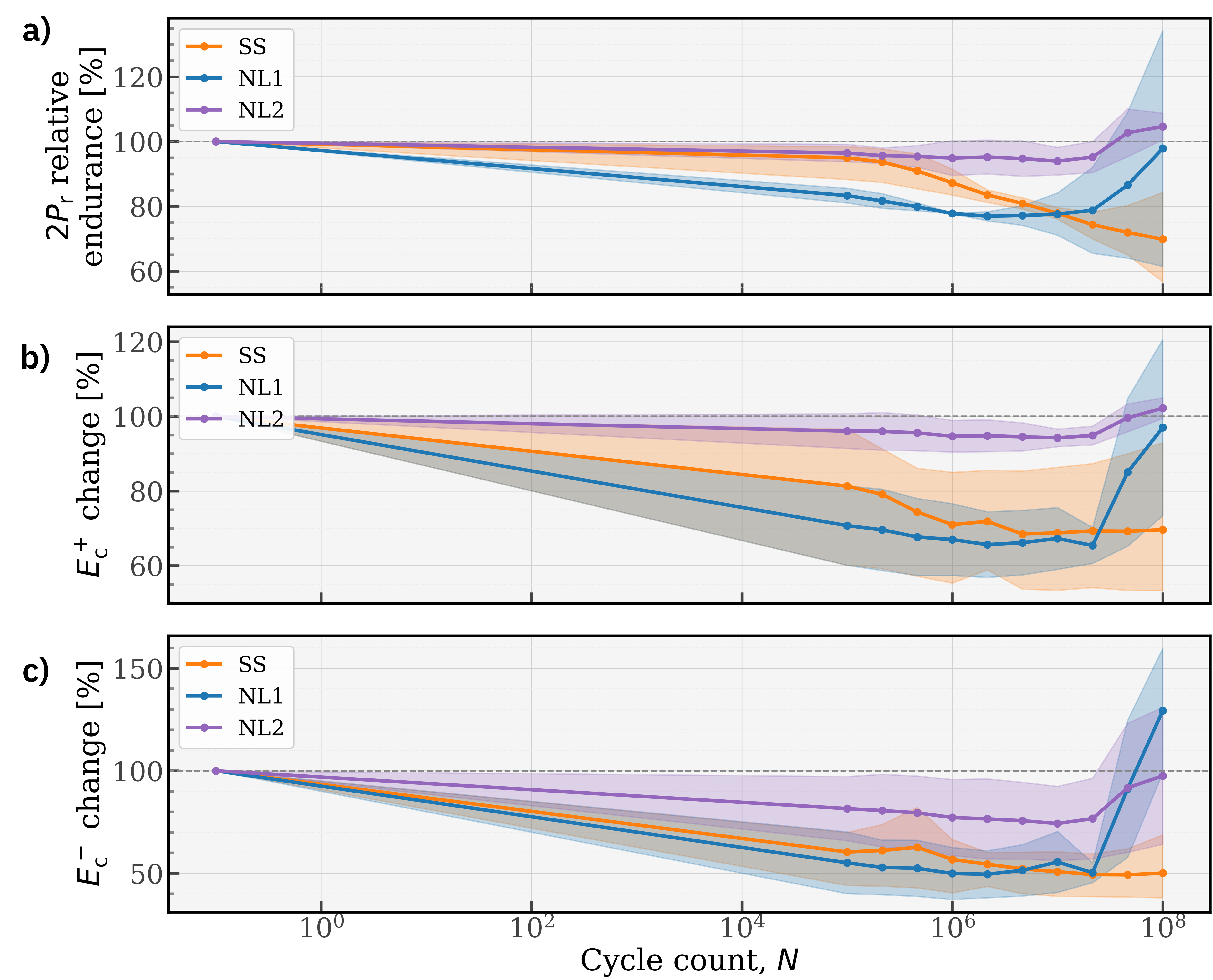}
  \caption{Endurance under continuous bipolar cycling. \textbf{(a)}~Normalized polarization window, \textbf{(b)}~normalized positive coercive-field magnitude, and \textbf{(c)}~normalized negative coercive-field magnitude, as functions of applied stress cycle count. Each quantity is expressed as a percentage of its reference value acquired after wake-up and before endurance cycling. Solid lines show the mean normalized values for SS, NL1, and NL2. Shaded bands span the minimum and maximum device values at each plotted cycle count. Dashed lines mark the 100\% reference level.}
  \label{fgr:endurance}
\end{figure}

Endurance was assessed by continuous bipolar cycling, interrupted at selected cycle counts for dynamic hysteresis measurements. Both cycling and diagnostic measurements reverse the polarization, so this protocol probes switching endurance and introduces additional switching stress compared with subcoercive capacitive readout. Capacitors from all three configurations were subjected to the same protocol through $10^{8}$ applied stress cycles (Figure~\ref{fgr:endurance}).

For each device, the measured \twopr{} window was normalized to its own reference value acquired after wake-up and before endurance cycling according to
\begin{equation}
  R_{2P_\mathrm{r}}(N)
  = 100\% \times
  \frac{2P_\mathrm{r}(N)}
       {2P_\mathrm{r}(N_\mathrm{ref})},
  \label{eq:polarization-endurance}
\end{equation}
where $N_\mathrm{ref}$ denotes the reference measurement before endurance cycling. The normalized values were then averaged across the measured devices within each configuration. The reported endurance therefore describes the mean relative change from each device's initial state rather than the absolute polarization window. The positive and negative coercive-field magnitudes were likewise normalized to their respective initial values for each device.

At $10^{8}$ stress cycles, the mean \twopr{} relative endurance reached approximately 70\%, 98\%, and 105\% for SS, NL1, and NL2, respectively. SS exhibited a progressive decrease in \twopr{}, consistent with polarization fatigue and a reduction of the polarization window (Supporting Information, Figure~S3).
NL1 \twopr{} initially decreased before increasing at late cycle counts, accompanied by increased leakage and asymmetry (Supporting Information, Figure~S3). 
NL2 maintained a comparatively stable polarization window, despite a positive loop-center shift and slightly increased leakage. 
These configuration-dependent trends show that the deposition sequence and nanolaminate period affect the evolution of the measured polarization window, switching fields, and loop asymmetry. The progressive polarization loss in SS is consistent with increasingly inhibited switching, while the broadening and asymmetry in NL1 indicate changes in switching fields and internal bias. Domain pinning, charge trapping, and defect redistribution provide possible explanations for these changes.\cite{truijen2026pinning,schenk2015bias,fengler2017pinning} Non-switching charge contributions may influence the measured windows, particularly the late increase observed in NL1. Thus, the near-initial final \twopr{} values of the nanolaminates do not imply unchanged ferroelectric switching. 
Nevertheless, all three configurations retained measurable polarization windows after $10^{8}$ applied stress cycles without a dedicated recovery sequence, with NL2 showing better preservation of the measured window; a possible structural origin is discussed below together with the STEM results.

The higher remanent polarization of NL1 at a comparable coercive field motivates its evaluation for capacitive readout. Previous work has linked such behavior to an enlarged capacitive memory window (CMW).\cite{mukherjee2025}

Therefore, small-signal $C$--$V$ measurements were performed on circular 40\,$\mu$m-radius SS and NL1 devices. The effective relative permittivity is reported on a full-stack basis as $\varepsilon_r=Cd/(\varepsilon_0A)$, with $d=13$\,nm (1\,nm \alox{} + 10\,nm HZO + 2\,nm \wox{}) and \(A=5.03\times10^{-5}\,\mathrm{cm}^{2}\).

\begin{figure}[H]
  \centering
  \includegraphics[width=\linewidth]{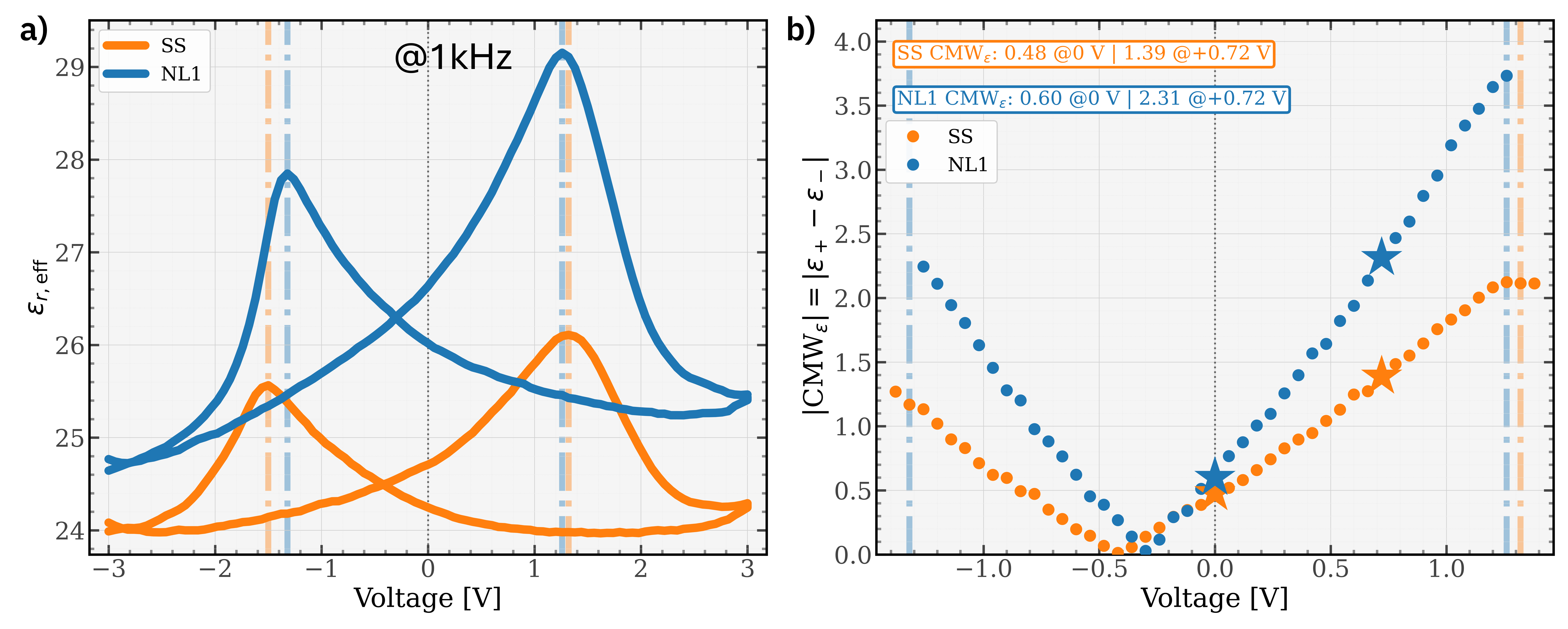}
  \caption{Capacitance--voltage characterization of SS and NL1 measured at 1\,kHz with a $\pm3$\,V double sweep on a 40\,$\mu$m-radius capacitor from each configuration. \textbf{(a)}~Effective full-stack relative permittivity; dash-dotted vertical lines indicate the branch maxima near the coercive voltages. \textbf{(b)}~$|\mathrm{CMW}_\varepsilon|$ as a function of read bias; stars mark the comparison points at 0 and $+0.72$\,V.}
  \label{fgr:cv}
\end{figure}

Both stacks exhibited a ferroelectric butterfly response (Figure~\ref{fgr:cv}a). The capacitive memory window is defined as $|\mathrm{CMW}_\varepsilon(V)|= |\varepsilon_{\mathrm{r}}^{\uparrow}(V)- \varepsilon_{\mathrm{r}}^{\downarrow}(V)|$, evaluated at a specified read bias.\cite{mukherjee2023cmw,mukherjee2025} In the displayed traces, the zero-bias branch separations were $|\mathrm{CMW}_\varepsilon|=0.48$ for SS and 0.60 for NL1, giving a 25\% increase for NL1. At the common measured subcoercive comparison bias of $+0.72$\,V, the windows increased to 1.39 for SS and 2.31 for NL1, corresponding to a 66\% enhancement of NL1 over SS. This therefore provides complementary evidence that the fine-period configuration strengthens capacitive modulation as well as switchable polarization.

\begin{figure}[H]
  \centering
  \includegraphics[width=0.7\linewidth]{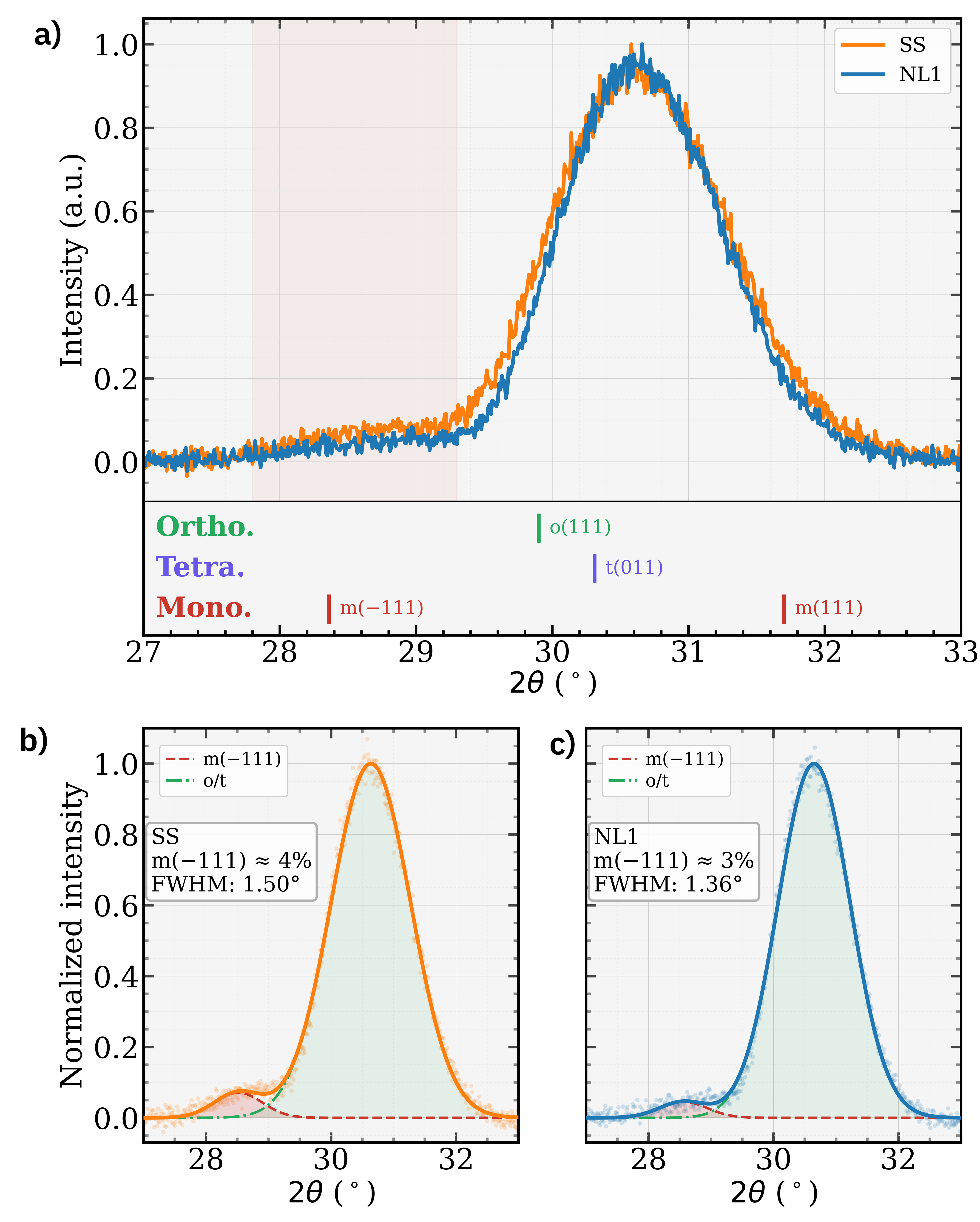}
  \caption{GIXRD characterization of SS and NL1 (Cu\,K$\alpha$, background-subtracted, normalized to the main peak). \textbf{(a)}~Diffraction patterns in the $27$--$33^{\circ}$ range; the shaded region highlights the monoclinic m($\bar{1}$11) shoulder.  Reference positions for the orthorhombic (Pca2$_1$), tetragonal (P4$_2$/nmc), and monoclinic (P2$_1$/c) phases are shown below. \textbf{(b,\,c)}~Two-peak pseudo-Voigt deconvolution of SS and NL1, respectively, showing the m($\bar{1}$11) component (red dashed) and the main o(111)/t(011) peak (green dash-dotted); inset values give the approximate monoclinic area fraction and the main-peak FWHM.}
  \label{fgr:xrd}
\end{figure}

NL1 showed higher polarization and capacitive modulation, motivating a comparison of its crystalline structure with SS. 
GIXRD and cross-sectional STEM were therefore used to examine the crystallographic phase composition and microstructure of the films.
GIXRD was performed on SS, the solid-solution reference, and NL1, the configuration with the highest switchable polarization (Figure~\ref{fgr:xrd}). 
Both patterns were dominated by a reflection near $2\theta\approx30.5^{\circ}$, that can correspond to both the polar orthorhombic o(111) and tetragonal t(011) phase of HZO.

Two-peak pseudo-Voigt deconvolution of the $27$--$33^{\circ}$ region (Figure~\ref{fgr:xrd}b,\,c) yielded a main-peak FWHM of $1.50\pm0.01^{\circ}$ for SS and $1.36\pm0.01^{\circ}$ for NL1, a 10\% reduction.  
The narrower NL1 peak may reflect larger coherent domains, reduced microstrain, and/or changes in the relative contributions of the unresolved orthorhombic and tetragonal reflections. These contributions cannot be separated by the present analysis, and the peak narrowing does not necessarily imply larger lateral grains.
In addition, SS exhibited a more pronounced low-angle shoulder near $28.5^{\circ}$, consistent with a greater monoclinic m($\bar{1}$11) contribution: the mean normalized intensity in the $27.5$--$29.5^{\circ}$ shoulder region was approximately 60\% higher for SS than for NL1.  The deconvolution yielded approximate fitted monoclinic-component area ratios of $\sim$4\% (SS) and $\sim$3\% (NL1); however, these values depend on the fitting model and should be regarded as indicative rather than precise.

These observations are consistent with the electrical findings. The approximately 10\% narrower main orthorhombic/tetragonal diffraction peak in NL1 provides the clearest quantitative evidence of a structural difference accompanying its higher switchable polarization. The weaker monoclinic shoulder is also consistent with a smaller contribution from the nonpolar monoclinic phase. The reduced monoclinic contribution may allow a larger fraction of the film to participate in ferroelectric switching, helping explain the higher switchable polarization in NL1.

Cross-sectional STEM provides complementary microstructural information. Multiple FIB lamellae were examined after crystallization of the material stack and after completion of device fabrication. Representative HAADF-STEM images are shown in Figure~\ref{fgr:pund}e. All three configurations were polycrystalline and contained predominantly columnar grains extending through the full film thickness. NL2 displayed alternating dark and bright bands with dimensions compatible with the nominal 1.7\,nm sublayer thickness, consistent with the persistence of layering after crystallization and confirmed by EDS measurements. In NL1, neither HAADF-STEM contrast nor the available EDS measurements reliably resolved the nominal 0.5\,nm \hfox/\zrox{} modulation. This could reflect intermixing during crystallization or compositional variations below the resolving capability of the measurements. The absence of resolved layering does not imply that NL1 and SS have identical final microstructures.

Indeed, lateral grain dimensions estimated from cross-sectional images of the final devices (Supporting Information, Figure~S4) were generally smaller in NL1 than in SS, with median values of approximately 6--7\,nm and 12--13\,nm, respectively. However, the crystallized material stacks examined before completion of device fabrication showed the opposite ordering of the median grain dimensions. A consistently smaller grain size in NL1 therefore could not be established across processing stages.

Despite the unresolved layering in NL1, its higher switchable polarization and weaker monoclinic shoulder indicate that the fine-period deposition sequence favors ferroelectric switching over SS. A possible explanation is that the initial \hfox/\zrox{} interfaces modify nucleation and grain growth during ms-FLA crystallization, even if the compositional modulation subsequently weakens through intermixing. This interpretation is supported by studies showing that the starting layer and sublayer thickness affect phase formation and ferroelectric properties in \hfox/\zrox{} nanolaminates.\cite{park2019nlmechanism,structural2024nanolaminate} The narrower main diffraction peak further indicates a modified crystalline microstructure. In contrast, NL2 retained observable layering but exhibited lower \twopr{} and lower coercive fields, showing that the persistence of distinct sublayers alone does not ensure an improved switching response. 

The retained layering may, however, account for the more stable measured window of NL2 under cycling (Figure~\ref{fgr:endurance}): the persisting \hfox/\zrox{} interfaces could hinder the field-driven migration and accumulation of oxygen vacancies and trapped charge that underlie fatigue, as proposed for \hfox/\zrox{} superlattices.\cite{wu2024slvacancy,peng2022slendurance} 

Together, these results demonstrate a nonmonotonic dependence of the electrical response on nanolaminate period, with NL1 providing the highest switchable polarization and enhanced capacitive modulation. The coarse-period NL2 instead showed lower coercive fields and a more stable measured window under cycling, but at the cost of a smaller polarization window.

The present data do not resolve the detailed crystallization pathway or separate the contributions of phase distribution, local strain, oxygen vacancies, and grain boundaries. 
Spatially resolved techniques, such as synchrotron-based nanodiffraction to probe local crystal structure and strain or atom-probe tomography to assess compositional modulation and intermixing, could provide further insight but are beyond the scope of this work.

\section{Conclusion}
\label{sec:conclusion}

This work identifies nanolaminate period as a key process parameter for BEOL-compatible, \wox-integrated ferroelectric capacitors for in-memory computing. At the same nominal total thickness, electrode stack, and crystallization conditions, the fine-period nanolaminate (NL1, $\approx$0.5\,nm sublayers) reached $\twopr{}=36.1\,\mu$C\,cm$^{-2}$ after wake-up, approximately 25\% above the solid-solution reference (SS) at comparable coercive fields, whereas the coarse-period nanolaminate (NL2, $\approx$1.7\,nm sublayers) fell 15\% below SS, with coercive-field magnitudes approximately 13\% lower than those of SS.
The relative advantage of NL1 was largest at low applied voltages, reaching approximately 1.6 times the SS polarization at $\approx$2\,V, and extended to capacitive modulation: at the subcoercive bias of $+0.72$\,V, its capacitive memory window was 66\% larger than that of SS.

All three configurations maintained measurable polarization windows after $10^{8}$ bipolar stress cycles without a dedicated recovery sequence. The mean normalized measured windows ended at approximately 70\%, 98\%, and 105\% of their initial values for SS, NL1, and NL2, respectively. NL2 showed the most stable measured window, although at lower initial polarization. In NL1, the late increase in \twopr{} coincided with loop rounding and asymmetry, suggesting a growing non-switching contribution. The near-initial final windows therefore do not imply unchanged ferroelectric switching.

Structurally, all configurations showed predominantly columnar grains. Compared with SS, NL1 exhibited an approximately 10\% narrower orthorhombic/tetragonal GIXRD peak and a weaker monoclinic shoulder; differences in lateral grain size were not consistent across processing stages. Discrete layering persisted in NL2 but was not resolved in NL1, potentially because of intermixing or measurement limitations. These observations support a link between deposition sequence, final microstructure, and electrical response even when discrete layering is not resolved, plausibly through modified nucleation and grain growth during crystallization.

Nanolaminate periodicity thus offers a means of tuning switchable polarization and cycling behavior: NL1 provides the highest polarization among the investigated configurations and a larger capacitive memory window than SS, while NL2 combines lower coercive fields with a more resilient measured window under cycling, at the cost of lower polarization. The polarization margin of NL1 may permit a milder ms-FLA step, such as lower flash energy or preheat temperature, while meeting a target switching response; this remains to be verified. Beyond in-memory computing, the high polarization and enlarged capacitive memory window of NL1 are promising for embedded nonvolatile storage, where wider separation between programmed states could increase the sensing margin. Further optimization of the interfacial layers to reduce their contribution to the equivalent oxide thickness, while preserving the capacitive memory window and limiting leakage, represents a direction for process development.

\section*{Supporting Information}
The Supporting Information is available from the corresponding authors.

\section*{Conflicts of Interest}
The authors declare no competing financial interest.

\section*{Acknowledgments}
We acknowledge the use of AI-based language tools for assistance in refining the clarity of the manuscript.
The authors acknowledge the BRNC at IBM Research Europe--Zurich and Hannes Dahlberg from Lund University for critical reading of the manuscript.
This work is funded by the European Union and SERI within the CONCEPT (grant ID: 101135946), TOPOCOM (grant ID: 101119608), and FIXIT (grant ID: 101135398) projects.

\providecommand{\latin}[1]{#1}
\makeatletter
\providecommand{\doi}
  {\begingroup\let\do\@makeother\dospecials
  \catcode`\{=1 \catcode`\}=2 \doi@aux}
\providecommand{\doi@aux}[1]{\endgroup\texttt{#1}}
\makeatother
\providecommand*\mcitethebibliography{\thebibliography}
\csname @ifundefined\endcsname{endmcitethebibliography}
  {\let\endmcitethebibliography\endthebibliography}{}

\end{document}